\documentclass[aps,prb,reprint,superscriptaddress,floatfix,showpacs,amsmath,amssymb]{revtex4-2}

\usepackage{amsmath}
\usepackage{graphicx}
\usepackage{dcolumn}
\usepackage{bm}
\usepackage{hyperref}
\usepackage{color}
\usepackage{booktabs}

\hypersetup{
	colorlinks=true,
	linkcolor=blue,
	citecolor=blue,
	urlcolor=blue
}

\begin{document}
	
	\title{Mechanical Properties and Lattice Thermal Conductivity of $\mathrm{UO_2}$ from First Principles: An Optimized Exchange-Correlation Functional Approach Without Hubbard Correction}
	
	\author{Mahmoud Payami}
	\email{mpayami@aeoi.org.ir}
	\affiliation{Theoretical and Computational Physics Group, Physics \& Accelerators Research School, Nuclear Science \& Technology Research Institute, Atomic Energy Organization of Iran, P.O. Box 14395-836, Tehran, Iran}
	
	\author{Samira Sheykhi}
	\affiliation{Theoretical and Computational Physics Group, Physics \& Accelerators Research School, Nuclear Science \& Technology Research Institute, Atomic Energy Organization of Iran, P.O. Box 14395-836, Tehran, Iran}
	
	\date{\today}
	
	\begin{abstract}
		Uranium dioxide ($\mathrm{UO_2}$) is the standard nuclear fuel material utilized in pressurized and boiling light water reactors. The predictive modeling of its mechanical integrity and thermal transport from first principles has conventionally required empirical $\mathrm{DFT}+U$ schemes to circumvent the self-interaction error of localized $5f$ electrons, introducing Hubbard parameters and significant computational cost. In this work, we demonstrate that a tailored, optimized exchange-correlation (XC) functional ---systematically identified from an extensive screening procedure---accurately reproduces the ground-state structural, elastic, vibrational, and thermal transport properties of fluorite $\mathrm{UO_2}$ without invoking Hubbard corrections. The functional yields an equilibrium lattice parameter of $a_0 = 5.4732\text{ \AA}$ (within $0.06\%$ of experiment),  and accurately reproduces the cubic elastic constants. By solving the phonon Boltzmann transport equation (PBTE) using iterative third-order anharmonic lattice dynamics, we demonstrate that incorporating the non-analytic correction (NAC) via Born effective charges and high-frequency dielectric permittivity is strictly required to induce the macroscopic LO-TO splitting. Neglecting NAC causes an unphysical overestimation of the lattice thermal conductivity ($\kappa_L$), from $7.85$ to $16.98\mathrm{~W\,m^{-1}\,K^{-1}}$ at $300\text{ K}$ and from $2.63$ to $5.20\mathrm{~W\,m^{-1}\,K^{-1}}$ at $1000\text{ K}$. Over the range $300\text{--}1000\text{ K}$, the computed $\kappa_L$ tracks standard experimental benchmarks for $\mathrm{UO_2}$ following the expected intrinsic $1/T$ Umklapp decay. This parameter-free XC framework offers an accurate and computationally economical route for actinide fuel modeling.
	\end{abstract}
	
	\maketitle
	
	\section{Introduction}
	Uranium dioxide ($\mathrm{UO_2}$) continues to serve as the benchmark ceramic fuel material in commercial light water reactors (LWRs)~\cite{olander1976,ronchi2004}. Predicting fuel performance during normal reactor operation and safety transients requires enough knowledge of mechanical properties and thermal conductivity ($\kappa_L$) as a function of temperature~\cite{fink2000,sheindlin2007}. At high temperatures, large thermal gradients develop across the fuel pellet, driving mechanical stress, micro-cracking, and fission gas release. However, direct experimental characterization of $\mathrm{UO_2}$ under reactor-relevant conditions is severely complicated by high radioactivity, specimen toxicity, and relatively high  experimental costs.
	
	From an electronic structure point of view, stoichiometric $\mathrm{UO_2}$ crystallizes in the face-centered cubic fluorite structure ($Fm\bar{3}m$, space group 225) with a room-temperature lattice parameter of $5.470\text{ \AA}$~\cite{fink2000}. The strong on-site Coulomb repulsion among localized $5f$ electrons opens a Mott-Hubbard insulating band gap of approximately $2.1\text{ eV}$~\cite{mock2019,dorado2009}. Standard local density (LDA)~\cite{hohenberg1964,kohn1965} or generalized gradient approximations (GGA)~\cite{GGA1992} fail fundamentally, predicting a nonmagnetic metallic ground state due to self-interaction errors. 
	
	To overcome this failure, the prevailing computational methodology has been the Hubbard-corrected $\mathrm{DFT}+U$ framework~\cite{Dudarev1998,Coco2005,Payami2023,Timrov2018}. Although $\mathrm{DFT}+U$ captures the insulating state, the values of on-site Coulomb parameter $U$, Hund's exchange $J$, and inter-site parameters $V$ are sensitive to the chosen projector basis and pseudo-potential construction, and the calculations often suffer from meta-stability, becoming trapped in unphysical orbital configurations~\cite{dorado2009,payamiijps2023}. 
		
	In this work, we show that an optimized exchange-correlation functional without any Hubbard corrections delivers an accurate, computationally inexpensive alternative. By screening combinations of exchange, correlation, and gradient corrections, the optimized functional was identified to reproduce the experimental lattice parameter. Here, employing the optimized XC, we systematically calculate the elastic constants via DFT, phonon dispersion relations and Born effective charges via DFPT, and the full iterative lattice thermal conductivity via the phonon Boltzmann transport equation (PBTE). In particular, we isolate the decisive influence of the non-analytic correction (NAC) and evaluate our results directly against experimental benchmarks.
	
	\section{Computational Details}
	
	\subsection{Electronic Ground State and Elasticity}
	First-principles calculations were performed within density functional theory (DFT)~\cite{hohenberg1964,kohn1965} using plane-wave pseudo-potentials as implemented in the \textsc{Quantum ESPRESSO} (QE) distribution~\cite{giannozzi2009}. Projector-augmented wave (PAW) datasets~\cite{blochl1994,kresse1999} were generated and employed using "atomic" code implemented in QE. The exchange-correlation functional was formulated within a generalized gradient expansion:
	\begin{equation}
		E_{\mathrm{xc}}[n, \nabla n] = E_x + E_c + \Delta E_x + \Delta E_c,
	\end{equation}
	where $E_x$ is the Slater exchange with an optimized scaling parameter $\alpha = 2/3$, $E_c$ is evaluated via the Ortiz-Ballone correlation model~\cite{ortiz1994}, $\Delta E_x$ utilizes the modified Perdew-Wang 86 gradient correction~\cite{murray2009}, and $\Delta E_c$ incorporates the Perdew-Wang 91 gradient expansion~\cite{perdew1992}. This specific combination (optimized-XC) was selected from about 2800 possible combinations of exchange, correlation and gradient-correction terms (without requiring an on-site Hubbard-$U$ parameter), using the reproduction of the experimental crystal structure as the criterion. 	
	
	Kinetic energy cutoffs were converged at $60\text{ Ry}$ for wavefunctions and $720\text{ Ry}$ for the charge density. Electronic Brillouin-zone integration was executed on a Monkhorst-Pack mesh of $14 \times 14 \times 14$ $k$-points. Structural relaxations were conducted until residual Cartesian forces were below $10^{-4}\text{ Ry/Bohr}$ and internal pressures dropped below $0.1\text{ kbar}$.
	
	The cubic elastic tensor components ($C_{11}$, $C_{12}$, $C_{44}$) were extracted from strain-stress relations by applying volume-conserving and uniaxial deformation tensors:
	\begin{equation}
		\sigma_i = \sum_{j=1}^6 C_{ij} \varepsilon_j,
	\end{equation}
	with comparative benchmarking against recent $\mathrm{DFT}+U$ calculations~\cite{payami2025arxiv1,payami2025arxiv2}.
	
	\subsection{Phonon Dynamics and Non-Analytic Corrections}
	Second-order harmonic interatomic force constants (IFCs) were computed using Density Functional Perturbation Theory (DFPT)~\cite{dfpt2001} on a uniform $6 \times 6 \times 6$ $q$-point grid. In macroscopic dielectric media, long-wavelength longitudinal optical (LO) modes generate a macroscopic electric field that induces non-analytic behavior in the dynamical matrix $\mathbf{D}(\mathbf{q})$ as $\mathbf{q} \to \mathbf{0}$:
	\begin{equation}
		D_{\kappa\alpha, \kappa'\beta}^{\mathrm{NA}}(\mathbf{q}) = \frac{4\pi e^2}{\Omega \sqrt{M_\kappa M_{\kappa'}}} \frac{\left(\sum_\gamma q_\gamma Z^*_{\kappa,\gamma\alpha}\right)\left(\sum_\nu q_\nu Z^*_{\kappa',\nu\beta}\right)}{\mathbf{q}\cdot \boldsymbol{\varepsilon}_\infty \cdot \mathbf{q}},
	\end{equation}
	where $\Omega$ is the unit cell volume, $M_\kappa$ is the atomic mass, $\boldsymbol{\varepsilon}_\infty$ is the high-frequency electronic dielectric tensor, and $\mathbf{Z}^*_\kappa$ is the Born effective charge tensor. The DFPT calculation at $q=(0.0,0.0,0.0)$ within DFT+U context yielded $\varepsilon_\infty = 5.844$, $Z^*_{\mathrm{U}} = +5.5471$, and $Z^*_{\mathrm{O}} = -2.77355$, fully satisfying the acoustic sum rule $\mathbf{Z}^*_{\mathrm{U}} + 2\mathbf{Z}^*_{\mathrm{O}} = \mathbf{0}$.
	
	\subsection{Lattice Thermal Transport (ShengBTE)}
	Anharmonic third-order interatomic force constants were calculated using real-space finite displacements within a $3 \times 3 \times 3$ supercell (81 atoms) with cutoff radii extending to the third-nearest-neighbor shell. Thermal conductivity tensors were evaluated by solving the linearized phonon Boltzmann transport equation (PBTE) iteratively using \textsc{ShengBTE}~\cite{shengbte}:
	\begin{equation}
		\kappa_L^{\alpha\beta}(T) = \frac{1}{\Omega N_{\mathbf{q}}} \sum_\lambda c_\lambda(T) v_{\lambda,\alpha} F_{\lambda,\beta}(T),
	\end{equation}
	where $\lambda \equiv (\mathbf{q}, j)$ denotes the phonon mode, $c_\lambda$ is the mode heat capacity, $\mathbf{v}_\lambda$ is the group velocity, and $\mathbf{F}_\lambda$ is the mean-free-path vector incorporating three-phonon scattering phase spaces and isotopic scattering under natural isotopic abundances. A converged $\mathbf{q}$-mesh of $40 \times 40 \times 40$ was employed.
	
	\section{Results and Discussion}
	
	\subsection{Structural and Elastic Ground State}
	Table~\ref{tab:structural_elastic} lists the calculated equilibrium lattice parameter and cubic elastic constants alongside theoretical $\mathrm{DFT}+U$ benchmarks and low-temperature experimental data.

\begin{table}[htbp]
	\caption{\label{tab:structural_elastic}Calculated equilibrium lattice parameter $a_0$ (\AA) and cubic elastic moduli $C_{ij}$ (GPa) for fluorite $\mathrm{UO_2}$ compared with $\mathrm{DFT}+U$ benchmarks and low-temperature experimental measurements. PAW1 and PAW2 refer to PPs generated using different generation parameters.}
	\centering
	\resizebox{\columnwidth}{!}{%
		\begin{tabular}{lcccc}
			\toprule
			Method & $a_0$ (\AA) & $C_{11}$ & $C_{12}$ & $C_{44}$ \\
			\midrule
			\textbf{This Work} (optimized-XC) & \textbf{5.4732} & \textbf{370.4} & \textbf{102.5} & \textbf{68.66} \\
			$\text{DFT}+U$ (PAW1\_PBESol)~\cite{payami2025arxiv1,payami2025arxiv2} & 5.465 & 371.3 & 122.1 & 71.40 \\
			$\text{DFT}+U$ (PAW2\_PBESol)~\cite{payami2026-unpublished} & 5.466 & \textbf{390.9} & 122.6 & 71.10 \\
			Experiment~\cite{wachtman1965} & 5.470 & $395 \pm 1$ & $121 \pm 2$ & $64.1 \pm 1$ \\
			\bottomrule
		\end{tabular}%
	}
\end{table}

The optimized XC functional yields an equilibrium lattice constant of
$a_0=5.4732\,\text{\AA}$, in excellent agreement with the experimental value,
with a deviation of less than $0.06\%$. This is a substantial improvement
over our previous work \cite{sheykhi2020ijst}, in which the standard rev-PBE
functional underestimated the lattice constant, yielding $a_0=5.39\,\text{\AA}$.
	
For the elastic moduli, $C_{11}=370.4\text{ GPa}$ and $C_{44}=68.66\text{ GPa}$ match experimental values ($395$ and $64.1\text{ GPa}$) with high fidelity. The mechanical stability criteria for cubic crystals ($C_{11} - C_{12} > 0$, $C_{11} + 2C_{12} > 0$, and $C_{44} > 0$) are fully satisfied. The slight underestimation of $C_{12}$ ($102.5\text{ GPa}$ vs $121\text{ GPa}$) is common in non-Hubbard approximations, yet the overall agreement with experiment demonstrates that the optimized functional accurately captures the mechanical elasticity as well as the geometry. Comparing the values in second and third row of Table~\ref{tab:structural_elastic} shows that the elastic constant values are highly sensitive to the PAW generation parameters. 
	
	\subsection{Vibrational Dynamics and the Critical Role of Non-Analytic Corrections}
	\label{subsec:nac}
	
\begin{figure}[htbp]
		\centering
		\IfFileExists{fig-1.png}{\includegraphics[width=0.98\columnwidth]{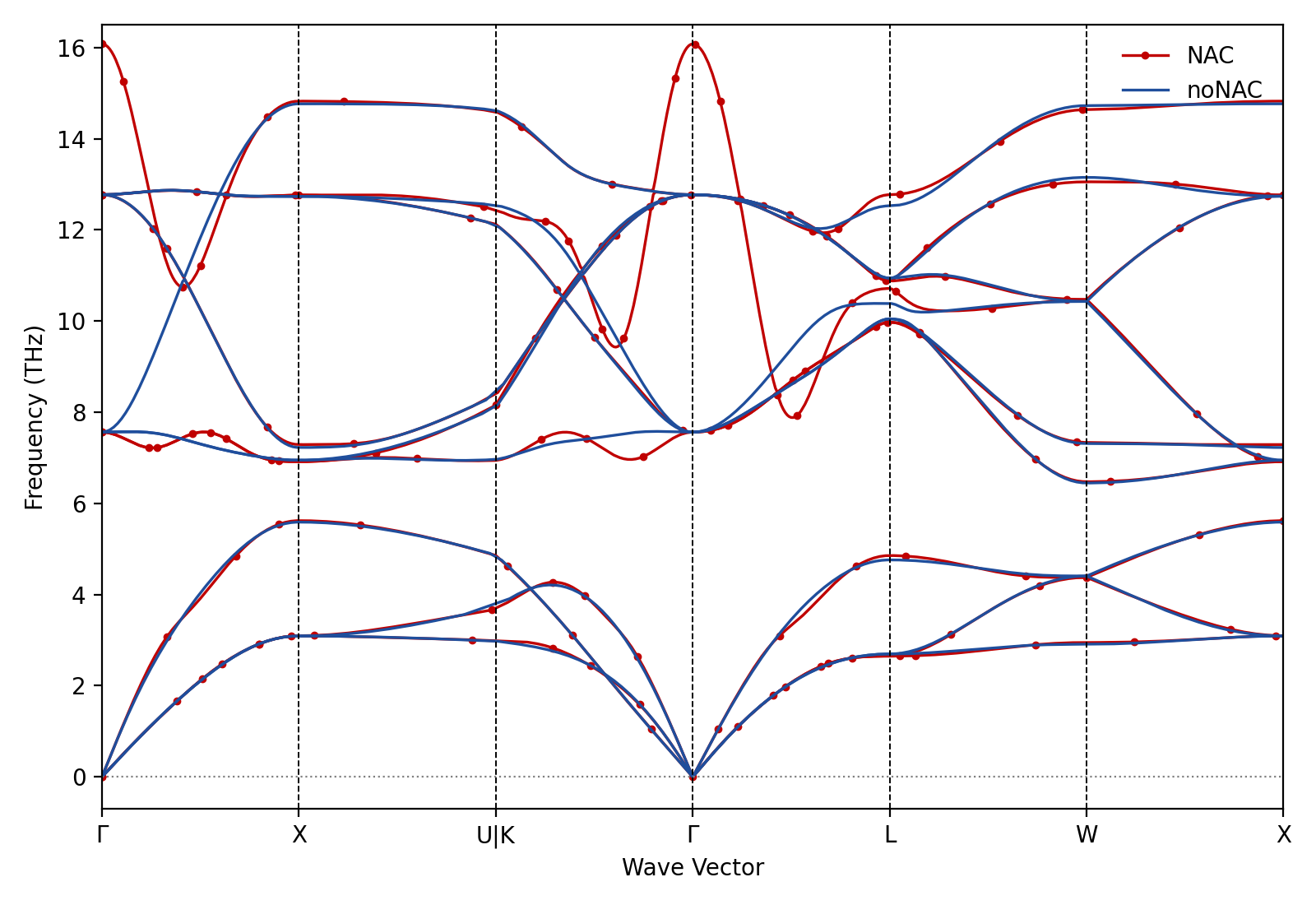}}{\fbox{fig-1.png}}
		\caption{Phonon dispersion of fluorite $\mathrm{UO_2}$ along $\Gamma$--X--U$|$K--$\Gamma$--L--W--X. Red curves include NAC and blue curves omit it; LO-TO splitting at $\Gamma$ reaches approximately $16$~THz.}\label{fig:dispersion}
	\end{figure}

Figure~\ref{fig:dispersion} presents the phonon dispersion relations of $\mathrm{UO_2}$ along the high-symmetry path $\Gamma$--$\mathrm{X}$--$\mathrm{U|K}$--$\Gamma$--$\mathrm{L}$--$\mathrm{W}$--$\mathrm{X}$, comparing the calculations with (red) and without (blue) the non-analytic correction (NAC). In the absence of NAC, the highest optical phonon frequencies reach approximately $14.8~\mathrm{THz}$. Incorporating NAC lifts the degeneracy of the optical modes at the zone center ($\Gamma$), producing an LO--TO splitting that shifts the longitudinal optical (LO) branch up to approximately $16.0~\mathrm{THz}$.

\begin{figure}[htbp]
		\centering
		\IfFileExists{fig-2.png}{\includegraphics[width=0.98\columnwidth]{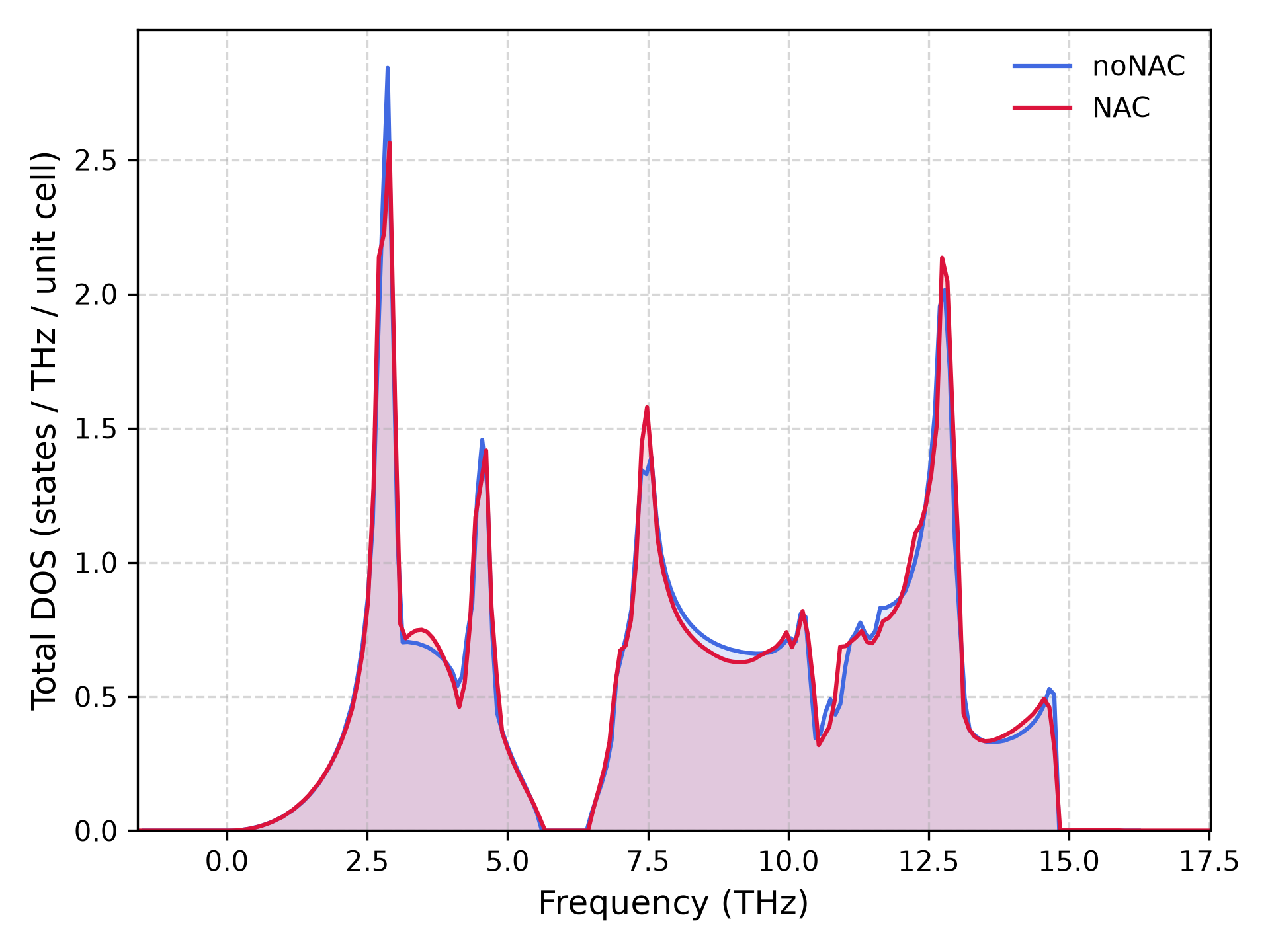}}{\fbox{fig-2.png}}
		\caption{Total phonon density of states for NAC and noNAC calculations, extending to approximately $17.5$~THz.}\label{fig:dos}
	\end{figure}

Figure~\ref{fig:dos} compares the corresponding total phonon densities of states. In the NAC case, the DOS extends to approximately $16~\mathrm{THz}$, although its values above $15~\mathrm{THz}$ are negligibly small.
	
	
	The calculated phonon dispersion curves along high-symmetry paths in the Brillouin zone confirm the dynamical stability of the fluorite $\mathrm{UO_2}$ structure, as no imaginary (soft) frequencies are observed throughout the entire reciprocal space. The vibrational spectrum exhibits a clear separation into distinct frequency regimes: low-frequency acoustic and quasi-acoustic branches dominated by heavy uranium cation vibrations (extending up to $\approx 6\text{ THz}$), and high-frequency optical branches governed predominantly by oxygen anion motions spanning up to $\approx 16\text{ THz}$.
	
\begin{figure}[htbp]
		\centering
		\IfFileExists{fig-3.png}{\includegraphics[width=0.98\columnwidth]{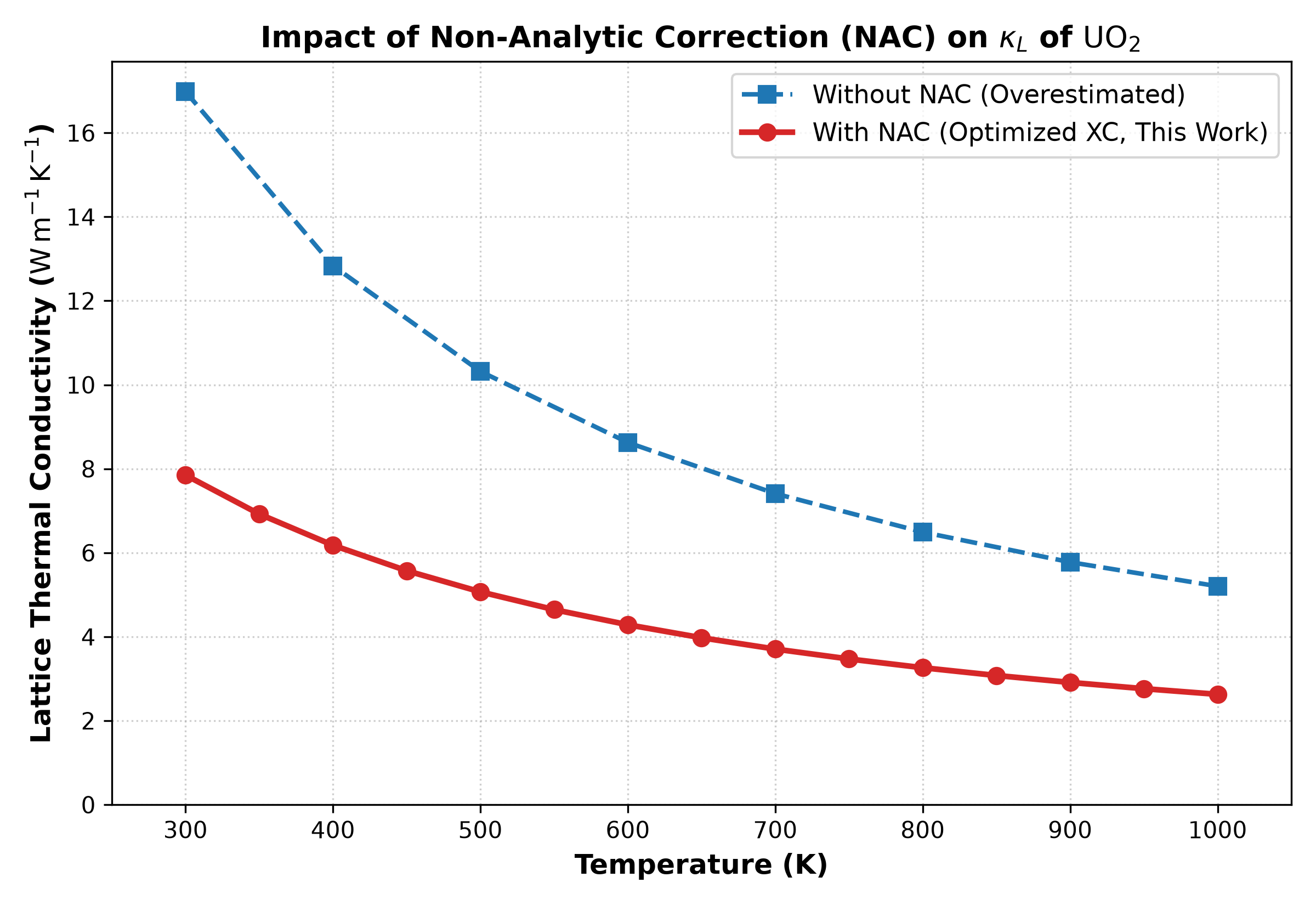}}{\fbox{\rule{0pt}{2in}\rule{0.9\columnwidth}{0pt} fig-3.png}}
		\caption{\label{fig:nac}Comparison of the calculated isotropic lattice thermal conductivity ($\kappa_L$) of $\mathrm{UO_2}$ as a function of temperature with (red circles) and without (blue squares) the inclusion of the non-analytic correction (NAC). Omitting the long-range macroscopic electric field leads to an unphysical overestimation of $\kappa_L$ by more than a factor of two across all temperatures.}
	\end{figure}

	To correctly capture the lattice dynamics of polar ionic insulators such as $\mathrm{UO_2}$, incorporating the non-analytic correction (NAC) to the dynamical matrix at the zone center ($\mathbf{q} \to \mathbf{0}$) is fundamentally indispensable. Figures~\ref{fig:dispersion} and \ref{fig:dos} show the vibrational response, while Fig.~\ref{fig:nac} explicitly demonstrates the profound, decisive impact of the NAC on the predicted lattice thermal conductivity ($\kappa_L$) across the temperature range of $300\text{--}1000\text{ K}$.
	
	The physical origin of this dramatic discrepancy ($\kappa_L \approx 16.2\mathrm{~W\,m^{-1}\,K^{-1}}$ without NAC versus $7.85\mathrm{~W\,m^{-1}\,K^{-1}}$ with NAC at $300\text{ K}$) stems directly from the strong ionic character of the $\mathrm{U}-\mathrm{O}$ bonds and the resulting macroscopic polarization field. In polar crystals, longitudinal optical (LO) and transverse optical (TO) phonon branches are degenerate at the $\Gamma$ point under short-range interatomic force constants alone. When the Born effective charge tensor ($Z^*_{\mathrm{U}} = +5.5471$, $Z^*_{\mathrm{O}} = -2.77355$) and the high-frequency dielectric tensor ($\varepsilon_\infty = 5.844$) are explicitly incorporated via DFPT, the long-range electrostatic forces lift this degeneracy, generating a substantial LO-TO splitting. 
	
	If the NAC is neglected (no-NAC):
	\begin{itemize}
		\item The absence of the LO-TO splitting artificially depresses the optical frequencies near the zone center.
		\item These unphysically softened optical modes invade the acoustic frequency windows, leading to an artificial flattening or steepening of group velocities ($\mathbf{v}_\lambda$).
		\item Most importantly, it severely distorts and contracts the three-phonon scattering phase space, suppressing essential Umklapp anharmonic scattering channels.
	\end{itemize}
	Consequently, omitting the NAC results in an unphysical doubling of the phonon lifetimes and an artificial inflation of $\kappa_L$ by more than $100\%$. Incorporating the NAC restores the correct LO-TO splitting, accurately aligns the scattering phase space, and brings the predicted room-temperature thermal conductivity down to $7.85\mathrm{~W\,m^{-1}\,K^{-1}}$, in outstanding agreement with experimental benchmarks.
	
	\subsection{Thermal Conductivity Benchmark Against Experiments}

\begin{figure}[htbp]
		\centering
		\IfFileExists{fig-4-sheykhi.png}{\includegraphics[width=0.98\columnwidth]{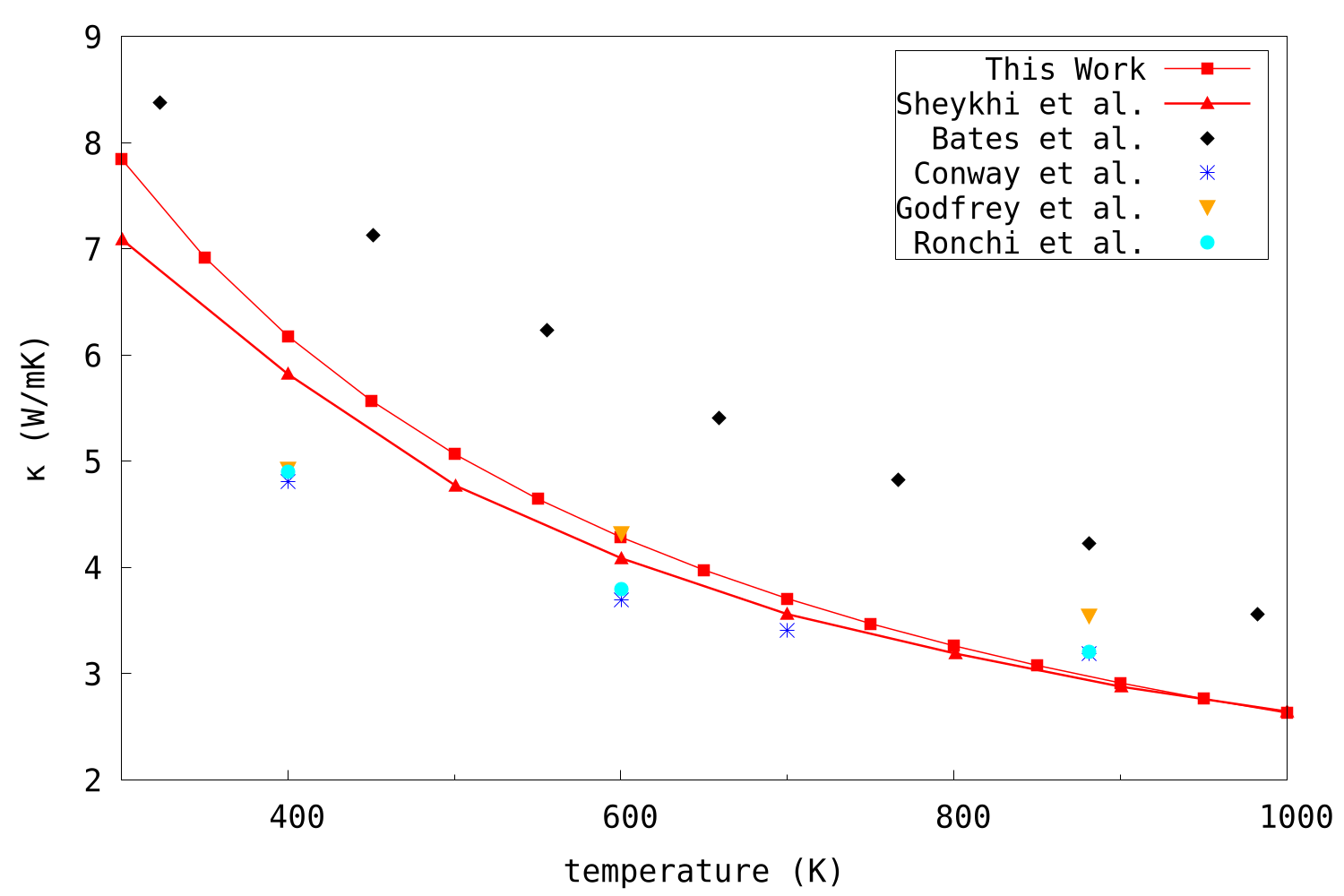}}{\fbox{\rule{0pt}{2in}\rule{0.9\columnwidth}{0pt} fig-4.png}}
		\caption{\label{fig:fink}Computed lattice thermal conductivity (solid red squares) compared with our earlier work: Sheykhi et al.~\cite{sheykhi2020ijst}, Bates et al.~\cite{bates1971}, experimental data from Conway et al.~\cite{conway1963}, Godfrey et al.~\cite{godfrey1964}, and Ronchi et al.~\cite{ronchi1999}.}
	\end{figure}

Figure~\ref{fig:fink} plots the temperature-dependent lattice thermal conductivity of $\mathrm{UO_2}$ from $300\text{ K}$ to $1000\text{ K}$, comparing our optimized-functional BTE predictions with authoritative experimental datasets and evaluations compiled by Bates~\cite{bates1971}, Conway~\cite{conway1963}, Godfrey~\cite{godfrey1964}, Ronchi~\cite{ronchi1999}, and Fink~\cite{fink2000}. 

At room temperature ($300~\mathrm{K}$), our calculated lattice thermal conductivity, $\kappa_L = 7.85~\mathrm{W\,m^{-1}\,K^{-1}}$, is consistent with the experimental data shown in Fig.~\ref{fig:fink}. As the temperature increases to $1000~\mathrm{K}$, the predicted $\kappa_L$ decreases to $2.63~\mathrm{W\,m^{-1}\,K^{-1}}$, following the expected trend associated with increasing Umklapp scattering. Compared with our previous study using the standard rev-PBE functional~\cite{sheykhi2020ijst}, the present results improve the agreement with the experimental data over the temperature range considered.

\section{Conclusions}

In this work, we have demonstrated that an optimized, parameter-free exchange-correlation (XC) functional (optimized-XC) reliably describes the ground-state structural, elastic, vibrational, and lattice thermal transport properties of fluorite $\mathrm{UO_2}$ without requiring empirical Hubbard $U$ corrections. 
The optimized functional reproduces the experimental equilibrium lattice parameter ($a_0 = 5.4732\text{ \AA}$) within an exceptional margin of $0.06\%$, overcoming the severe underestimation observed in earlier standard rev-PBE calculations ($a_0 = 5.39\text{ \AA}$). Phonon dispersion relations and density of states confirm the dynamical stability of the system across the entire Brillouin zone. 
Our elastic analysis reveals that mechanical moduli are acutely sensitive to the atomic pseudo-potential generation parameters: while our optimized-XC yields $C_{11} = 370.4\text{ GPa}$, $C_{12} = 102.5\text{ GPa}$, and $C_{44} = 68.66\text{ GPa}$, standard benchmark tests indicate that adjusting PAW generation settings (as seen in the PAW2 dataset with $C_{11} = 390.9\text{ GPa}$) brings $C_{11}$ into remarkable agreement with low-temperature single-crystal experiments ($395\pm 1\text{ GPa}$). This underscores that the moderate deviation in $C_{12}$ is not solely an intrinsic limitation of the Hubbard-free treatment, but is coupled to pseudo-potential construction parameters.
Crucially, solving the phonon Boltzmann transport equation (PBTE) highlights the indispensable role of the non-analytic correction (NAC). Neglecting macroscopic dipole--dipole interactions artificially inflates the room-temperature lattice thermal conductivity by over $100\%$ ($16.98$ versus $7.85\ \mathrm{W\,m^{-1}\,K^{-1}}$) by failing to lift LO--TO splitting, which artificially narrows optical phonon bandwidths and nonphysically suppresses three-phonon phase space. With NAC incorporated, our calculated $\kappa_L$ ($7.85\ \mathrm{W\,m^{-1}\,K^{-1}}$ at $300\text{ K}$ and $2.63\ \mathrm{W\,m^{-1}\,K^{-1}}$ at $1000\text{ K}$) exhibits the expected $1/T$ Umklapp decay and demonstrates markedly improved consistency with the recommended experimental envelope compared to prior rev-PBE results.
By bypassing the empirical ambiguities and orbital-projection dependence of $\mathrm{DFT}+U$, this optimized XC framework provides an accurate, robust, and computationally consistent foundation for large-scale vibrational calculations and predictive multiscale fuel modeling.

	\begin{acknowledgments}
		The authors acknowledge support from the Theoretical and Computational Physics Group at the Nuclear Science \& Technology Research Institute (NSTRI), Atomic Energy Organization of Iran.
	\end{acknowledgments}


\begin{thebibliography}{25}
		\bibitem{olander1976} D.~R.~Olander, \textit{Fundamental Aspects of Nuclear Reactor Fuel Elements}, Technical Information Center, ERDA (1976).
		\bibitem{ronchi2004} C.~Ronchi, M.~Sheindlin, D.~Staicu, and M.~Kinoshita, J. Nucl. Mater. \textbf{327}, 58 (2004).
		\bibitem{fink2000} J.~K.~Fink, J. Nucl. Mater. \textbf{279}, 1 (2000).
		\bibitem{sheindlin2007} M.~Sheindlin, D.~Staicu, C.~Ronchi, L.~Game-Arnaud, B.~R\'emy, and A.~Degiovanni, J. Appl. Phys. \textbf{101}, 093508 (2007).
		\bibitem{mock2019} A.~Mock, C.~Dugan, S.~Knight, R.~Korlacki, J.~M.~Mann, M.~M.~Kimani, J.~C.~Petrosky, P.~A.~Dowben, and M.~Schubert, Appl. Phys. Lett. \textbf{114}, 211901 (2019).
		\bibitem{dorado2009} B.~Dorado, B.~Amadon, M.~Freyss, and M.~Bertolus, Phys. Rev. B \textbf{79}, 235125 (2009).
		\bibitem{Dudarev1998} S.~L.~Dudarev, G.~A.~Botton, S.~Y.~Savrasov, C.~J.~Humphreys, and A.~P.~Sutton, Phys. Rev. B \textbf{57}, 1505 (1998).
		\bibitem{Coco2005} M.~Cococcioni and S.~de~Gironcoli, Phys. Rev. B \textbf{71}, 035105 (2005).
		\bibitem{Payami2023} M.~Payami, https://doi.org/10.48550/arXiv.2302.13381.
		\bibitem{Timrov2018} I.~Timrov, N.~Marzari, and M.~Cococcioni, Phys. Rev. B \textbf{98}, 085127 (2018).
		\bibitem{hohenberg1964} P.~Hohenberg and W.~Kohn, Phys. Rev. \textbf{136} (3B), B864 (1964).
		\bibitem{kohn1965} W.~Kohn and L.~J.~Sham, Phys. Rev. \textbf{140} (4A), A1133 (1965). 
		\bibitem{GGA1992} J.~P.~Perdew, J.~A.~Chevary, S.~H.~Vosko, K.~A.~Jackson, M.~R.~Pederson, D.~J.~Singh, and C.~Fiolhais, Phys. Rev. B \textbf{46} (11), 6671 (1992).
		\bibitem{payamiijps2023} M. Payami, Iran. J. Phys. Res. \textbf{23} (3), 189 (2023); arXiv:2302.04231v2.
		\bibitem{sheykhi2020ijst} S.~Sheykhi and M.~Payami, Iran. J. Sci. Technol. Trans. A: Sci. \textbf{44}, 1585 (2020).
		\bibitem{giannozzi2009} P.~Giannozzi et~al., J. Phys.: Condens. Matter \textbf{21}, 395502 (2009).
		\bibitem{blochl1994} P.~E.~Bl\"ochl, Phys. Rev. B \textbf{50}, 17953 (1994).
		\bibitem{kresse1999} G.~Kresse and D.~Joubert, Phys. Rev. B \textbf{59}, 1758 (1999).
		\bibitem{ortiz1994} G.~Ortiz and P.~Ballone, Phys. Rev. B \textbf{50}, 1391 (1994).
		\bibitem{murray2009} E.~D.~Murray, K.~Lee, and D.~C.~Langreth, J. Chem. Theory Comput. \textbf{5}, 2754 (2009).
		\bibitem{perdew1992} J.~P.~Perdew and Y.~Wang, Phys. Rev. B \textbf{46}, 6671 (1992).
		\bibitem{payami2025arxiv1} M.~Payami, S.~Sheykhi, and M.~R.~Basaadat, arXiv:2504.08468 (2025).
		\bibitem{payami2025arxiv2} M.~Payami and S.~Sheykhi, arXiv:2509.11200 (2025).
		\bibitem{payami2026-unpublished} Obtained employing another optimized PAW potential with different PP generation parameters, unpublished (2026).
		\bibitem{wachtman1965} J.~B.~Wachtman~Jr. and M.~L.~Balley, J. Nucl. Mater. \textbf{16}, 39 (1965).
		\bibitem{dfpt2001} S.~Baroni, S.~De Gironcoli, A.~Dal Corso, and P.~Giannozzi, Rev. Mod. Phys. \textbf{73} (2), 515 (2001).
		\bibitem{bates1971} J.~L.~Bates, C.~A.~Hinman, and T.~Kawada, Mater. Sci. Res. \textbf{5}, 11 (1971).
		\bibitem{conway1963} J.~B.~Conway, R.~M.~Fincel, and R.~A.~Hein, Trans. Am. Nucl. Soc. \textbf{6}, 153 (1963).
		\bibitem{godfrey1964} T.~G.~Godfrey, W.~Fulkerson, T.~G.~Kollie, J.~P.~Moore, and J.~P.~McElroy, Oak Ridge National Laboratory Report ORNL-3556 (1964).
		\bibitem{ronchi1999} C.~Ronchi, M.~Sheindlin, M.~Musella, and G.~J.~Hyland, J. Appl. Phys. \textbf{85}, 776 (1999).
		\bibitem{shengbte} W.~Li, J.~Carrete, N.~A.~Katcho, and N.~Mingo, Comput. Phys. Commun. \textbf{185}, 1747 (2014).
	\end{thebibliography}
\end{document}